# A privacy-assessed synthetic cohort of longitudinal laboratory and diabetes-clinic histories: generation, fidelity, usefulness and limits

M. Amin Yazdi

Founder and CEO, NexTechnologies OÜ, Tallinn, Estonia

Correspondence: salamat@ayazdi.net

## Abstract

Linked longitudinal laboratory and diabetes-clinic records are rarely available for independent research. We describe a synthetic cohort generated from the records of a clinical laboratory and a diabetes clinic covering 2012 to 2025. Edition 1 contains 194,745 synthetic patient histories, of which 12,456 carry a structured diabetes-clinic profile with medicines, vital signs, visit questions and clinical risk scores. Sequential conditional tree models generated the laboratory histories and a separate layer generated the clinic documentation. Models trained on the edition alone and tested on real held-back patients reached areas under the ROC curve of 0.729, 0.850 and 0.710 for a subsequent high glycated haemoglobin, fasting glucose and LDL cholesterol result. Privacy was assessed empirically by comparing patients whose records were used with patients whose records were not: membership could not be told apart from chance and no sensitive field was easier to infer for the former. The clinic layer remains distinguishable from real records, several clinic fidelity checks fail, the privacy rules were revised after earlier results were known, and the edition carries no formal privacy guarantee. The edition is licensed to named recipients; an evaluation sample is openly available.

## Background and summary

Diabetes care rests on repeated measurement. Current standards of care recommend that glycaemic status be assessed at regular intervals and set goals for glycated haemoglobin, blood pressure and LDL cholesterol that depend on the patient [1]. Models that predict a patient’s next result, or the course of the disease, need histories of such measurements to learn from. Linked longitudinal laboratory and diabetes-clinic histories are rarely available for independent work, because patient records are sensitive and cannot be shared as they are. A synthetic dataset can help only if it keeps what makes such records useful: which patients return, which tests are ordered together, what staff record at each visit, and how a patient’s values move over time. It must also be shown not to disclose the people whose records it was built from.

Edition 1 of the SALAMAT cohort contains 194,745 synthetic patient histories and 341,083 occupied quarters. The laboratory histories describe testing over time. An independent clinic draw adds documented conditions, vital signs and medication events; within it, 12,456 histories have structured profiles covering 53,360 occupied quarters. This paper reports how the edition was made, how closely it follows the source, how well models trained on it perform on real patients, and how its privacy was assessed, including where it falls short.

## Methods

### Setting, consent and source repair

The sources were a clinical laboratory and a diabetes clinic. The 14 annual laboratory backups hold recorded laboratory events from 2012 to 2025. Transcribed paper histories and structured electronic clinic data extend to 2026. Every laboratory and clinic patient has signed a data consent form since 2011; the ethics statement is given under Declarations.

Each value keeps its source text, the evidence for its unit and date, and a provenance grade from exactly recorded to unresolved. The released laboratory backbone used only the upper grades. Local HbA1c results crossed 13 kit periods and were aligned to the laboratory’s final scale. The supplement gives the repair rules and grades.

### Cohort, split and time

Generation and assessment ran on the data holder’s own machine in the European Union. Records with supporting identity links were kept together in an evaluation group, and groups were allocated before any fitting: 70% to the generator pool, 15% to validation and 15% to test. The fitting pool contained 102,640 records in 65,015 groups, of which 45,991 laboratory and 47,324 clinic records were eligible (Supplementary Table 1). Time runs in quarters from a patient’s first eligible observation; a quarter with any measurement is a visit.

### Generation

Figure 1 follows the records through to the edition. Sequential conditional tree models sampled the time to return, the tests measured, their results and the end of observation, each conditional on the patient’s history. Candidate generators were compared on the same frozen tests; successive rounds passed 6, 9 and 11 of 15 verdicts, and Round 4 was kept.

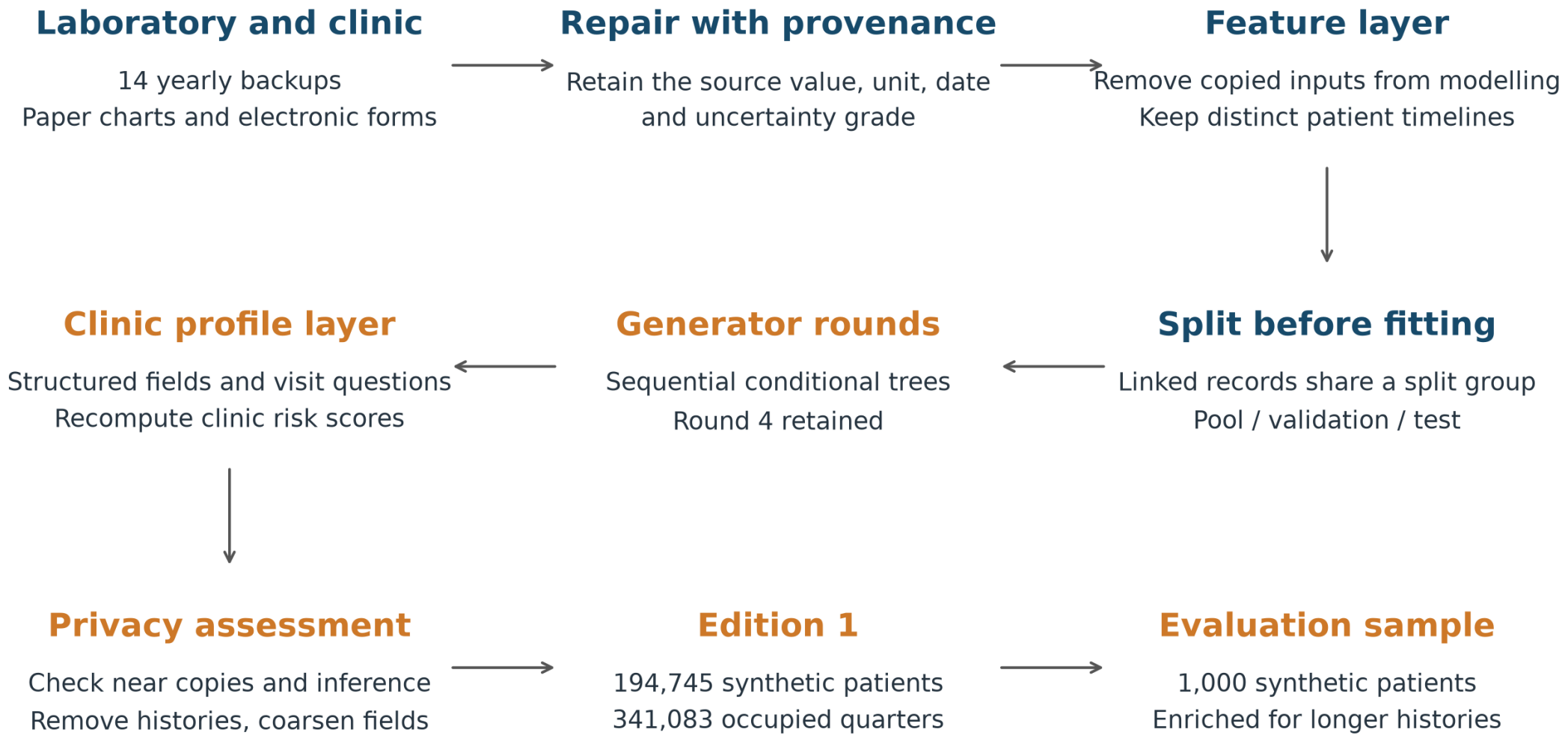

**Figure 1.** Separate laboratory and clinic draws were fitted only on the generator pool. The split preserves possible identity links without merging timelines. Profiles enrich clinic histories with diabetes evidence. Of 200,000 histories in the delivered twin, 194,745 remained after screening. The sample overrepresents longer histories.

A clinic layer, fitted to 1,449 pool records, added 25 undated profile fields and, per visit, whether each item was documented and its value. It was calibrated so that documentation is as frequent per quarter and per patient as in the real clinic. It includes 8 questions asked at visits (diet, stress, activity, regular medicine use, medicine before the test, other medicines, side effects and glucometer use) and the clinic’s risk calculators.

A separate candidate used AIM [2], a mechanism with a formal differential privacy bound. It cleared the privacy screens at every budget tested but passed no fidelity dimension, so it was not used (Table 7).

**Table 7. Formal privacy comparison**

| Product | Group epsilon | Empirical privacy | Overall verdicts | Fidelity dimensions passed | Disposition |
| --- | --- | --- | --- | --- | --- |
| AIM | 1 | Both draws cleared all five privacy screens | 0 of 8 | 0 of 6 | Internal only |
| AIM | 4 | Both draws cleared all five privacy screens | 0 of 8 | 0 of 6 | Internal only |
| AIM | 8 | Both draws cleared all five privacy | 0 of 8 | 0 of 6 | Internal only |
| | | screens | | | |
| Edition | No formal bound | Both layouts and fixed sample cleared the final empirical marks | Laboratory 7 of 8, clinic 3 of 7 | Laboratory 6 of 6, clinic 3 of 6 | Named-recipient evaluation |

AIM used a twelve-test projection and evaluation-group privacy accounting. The draws share each fitted mechanism. Results from different layouts and audit protocols are descriptive comparisons. No AIM budget passed a fidelity dimension. Composed epsilon for the three revised fits was 9.167646 at delta 0.000001. Including earlier AIM fits gives 13.705992. The edition carries no formal bound, and neither empirical audit bounds a subsequent release decision.

## Privacy assessment and coarsening

The assessment compared how the synthetic data relate to patients in the fitting pool with how they relate to validation patients, whom the generator never saw. It examined exact and near copies, profiles unique to a pool patient, membership, inference of sensitive fields and repeated sequences of results. Singling out, linkage and inference are the criteria by which the European data protection authorities’ opinion on anonymisation techniques judges a release [3]; they were computed with the Anonymeter framework [4].

The removal rules were written in succession, each after the result of the previous set was known (Table 4). The initial rules removed every history sharing a rare pattern, an extreme value or a repeated sequence with a pool patient: 117,217 histories, leaving 441 clinic profiles. Because such matches were as frequent against unseen patients, the next rules replaced those removals by a comparison with unseen patients, kept the removal of repeated sequences, and removed 11,969 histories, leaving 8,626 profiles. The final rules treated repeated sequences in the same comparative way. They removed near copies and profiles unique to a pool patient, capped measurements at the 0.5 and 99.5 percentiles, gave age in bands of 5 years and omitted calendar dates. They removed 5,255 of 200,000 histories.

**Table 4. Privacy rules in the order written**

| Rule set | Rule applied | Removed | Retained | Clinic profiles retained | Outcome and reason for revision |
|---|---|---|---|---|---|
| First | Exact or near copy, rare pattern, extreme or repeated backbone triple | 117,217 | 82,783 | 441 | Sample profile quota could not be filled. Long histories had more opportunities to match. |
| Second | Exact or near copy and unique full profiles. Cap extremes, suppress rare | 11,969 | 188,031 | 8,626 | Edition passed. The sample missed three upper interval limits. |
| | categories and veto matching triples | | | | |
| Third | Screen before and after coarsening. Retain near-copy and unique-profile vetoes. Compare triple rates against equal-sized panels | 5,255 | 194,745 | 12,456 | Edition and sample passed. Sample uses a point estimate, edition the upper confidence limit. |

Each run began with the same 200,000 synthetic histories. Each revision followed inspection of the preceding result. The assessment opened validation three times. The final criteria were sealed before their own run. This history limits independent confirmation.

## Data records

The edition has tables for laboratory timelines and visits (98,250 histories), clinic timelines and visits (96,495 independent histories), profiles and profile visits (Table 6). A dictionary describes every column. The edition is licensed to named recipients under commercial or research terms. An evaluation sample of 1,000 patients with 3,921 visits, enriched for longer histories, is openly available on Zenodo under non-commercial terms of use. Requests for the edition go to the data holder (salamat@ayazdi.net).

**Table 6. Edition inventory**

| Table | Patients | Rows | Columns | Columns grouped by unit or role |
|---|---|---|---|---|
| timeline_lab | 98,250 | 329,977 | 61 | % (2), 10^9/L (1), U/L (3), band (23), bitmask (1), category (3), flag (2), g/dL (1), index (1), key (2), mEq/L (2), mIU/L (1), mL/min/1.73 m2 (1), mg/dL (12), mg/g (1), ng/mL (1), pg/mL (1), quarters (2), years (1) |
| visits_lab | 98,250 | 171,676 | 84 | band (48), category (3), flag (2), index (1), key (2), mL/min/1.73 m2 (1), mg/dL (1), quarters (2), quarters, band (23), years (1) |
| timeline_clinic | 96,495 | 333,808 | 100 | % (2), 10^9/L (1), U/L (3), band (26), bitmask (1), category (3), flag (35), g/dL (1), index (1), key (2), kg (1), mEq/L (2), mIU/L (1), mL/min/1.73 m2 (1), mg/dL (12), mg/g (1), mmHg (2), ng/mL (1), pg/mL (1), quarters (2), years (1) |
| visits_clinic | 96,495 | 169,407 | 192 | band (54), category (3), flag (68), index (1), key (2), mL/min/1.73 m2 (1), mg/dL (1), quarters (2), quarters, band (59), years (1) |
| profiles | 12,456 | 12,456 | 26 | category (2), cm (1), flag (19), key (1), kg (1), kg/m2 (1), years, band (1) |
| profile_visits | 12,456 | 53,360 | 65 | % (1), category (15), codes (4), flag (37), index (1), key (1), kg (1), kg/m2 (1), mL/min (1), mmHg (2), quarters (1) |

Timeline rows include empty elapsed quarters. Visit rows are occupied quarters. Profile rows describe a subset of clinic patients and profile visits overlap clinic visits. Summing all row counts would double-count visits. Exact age was removed and some clinical channels have no remaining observations.

# Technical validation

## Fidelity

Supplementary Table 2 compares every laboratory test with the pool, beside the distance between disjoint real portions. Figure 2 shows the main distributions; median fasting glucose was 98 mg/dL in the pool and 98 mg/dL in the edition. Figure 3 shows correlations between tests, Figure 4 the course within a patient (adjacent-quarter correlation of glycated haemoglobin 0.587 in the pool and 0.631 in the edition), Figure 5 moves across the 8% boundary, and Figure 6 the visit process. A single visit accounts for 77.9% of pool records and 77.6% of edition histories, so the longitudinal panels describe a selected returning population.

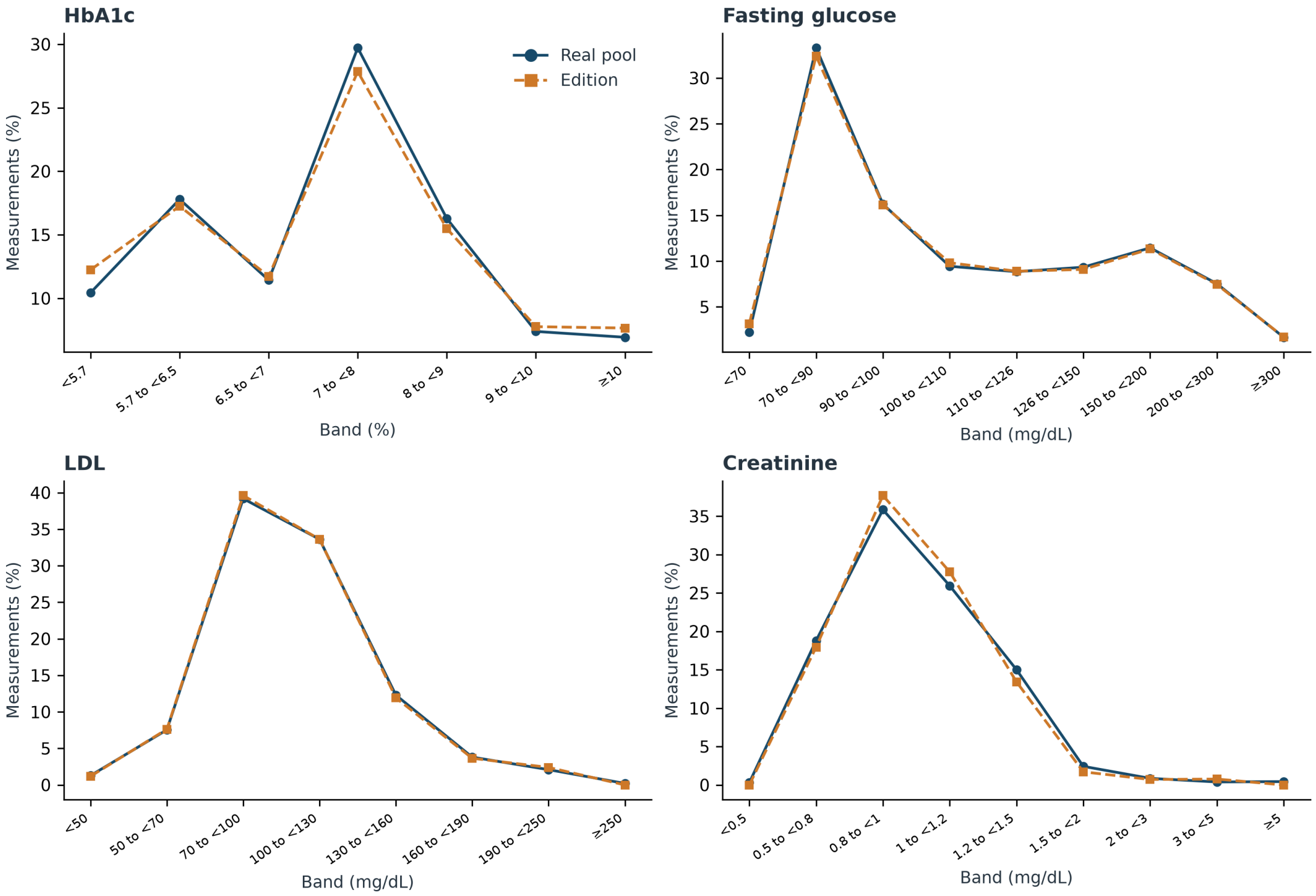

**Figure 2.** The laboratory layout includes 45,991 pool records and 98,250 edition histories. Each point is the share of observed results in a prespecified band. A gap withholds a band with insufficient real contributors. Capping and grouping conceal within-band tail differences.

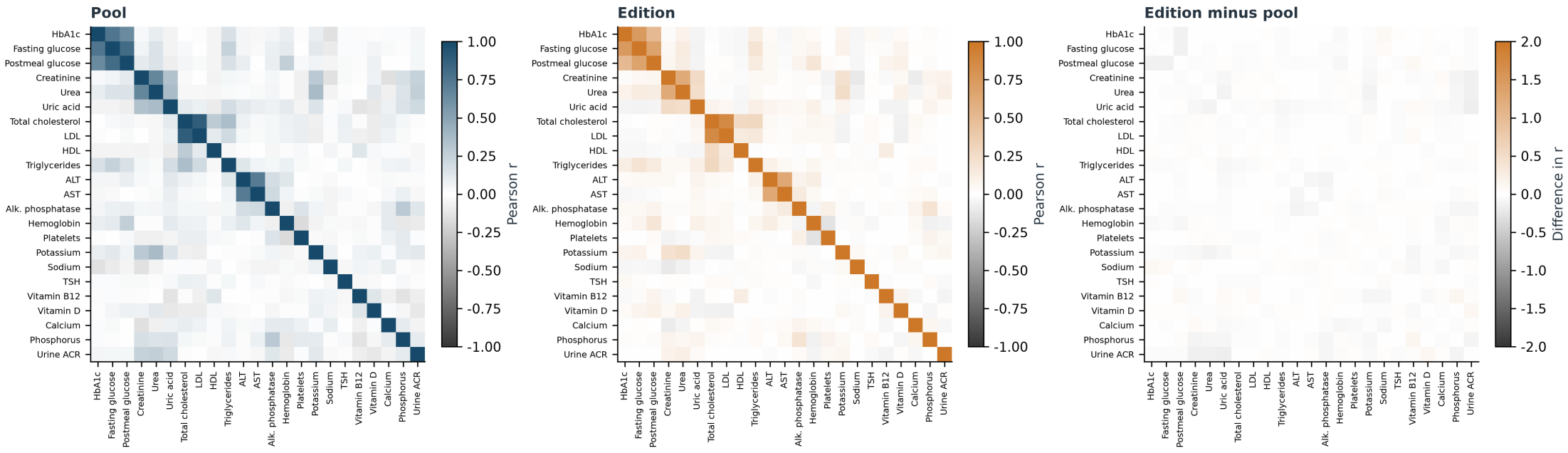

**Figure 3.** The laboratory layout includes 45,991 pool records and 98,250 edition histories. Pairwise complete measurements in the same quarter. Dark grey indicates negative correlation, white zero and colour positive correlation. Flat grey cells are unavailable. Different pairs represent different tested populations. The difference panel spans the full possible difference.

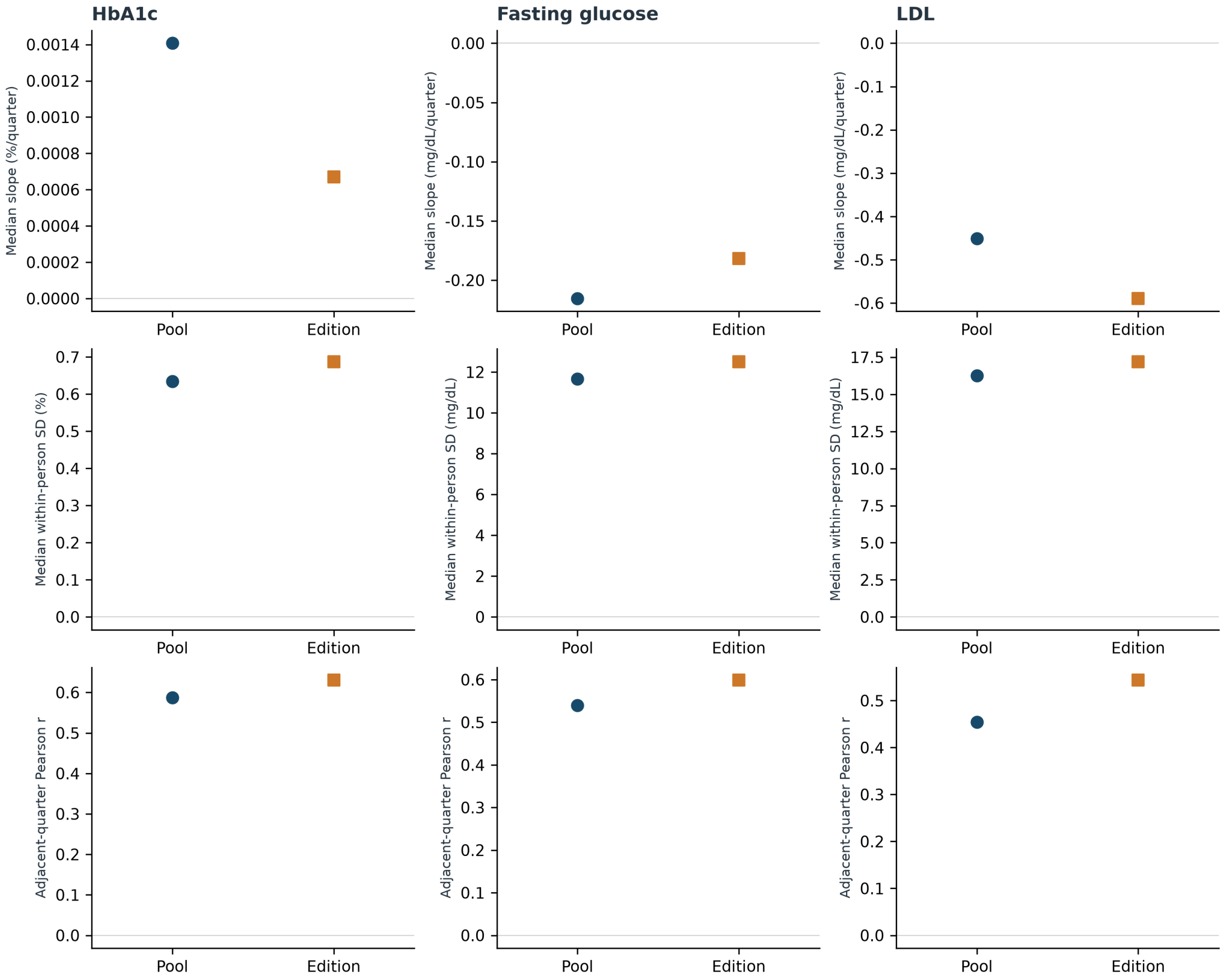

**Figure 4.** The laboratory layout includes 45,991 pool records and 98,250 edition histories. Slopes use least squares against elapsed quarters. Sample SD and slope each contribute once per repeatedly tested patient. Correlation pools measurements exactly one quarter apart. Sparse repeats select for returning patients. Clinic within-person fidelity deteriorated after filtering.

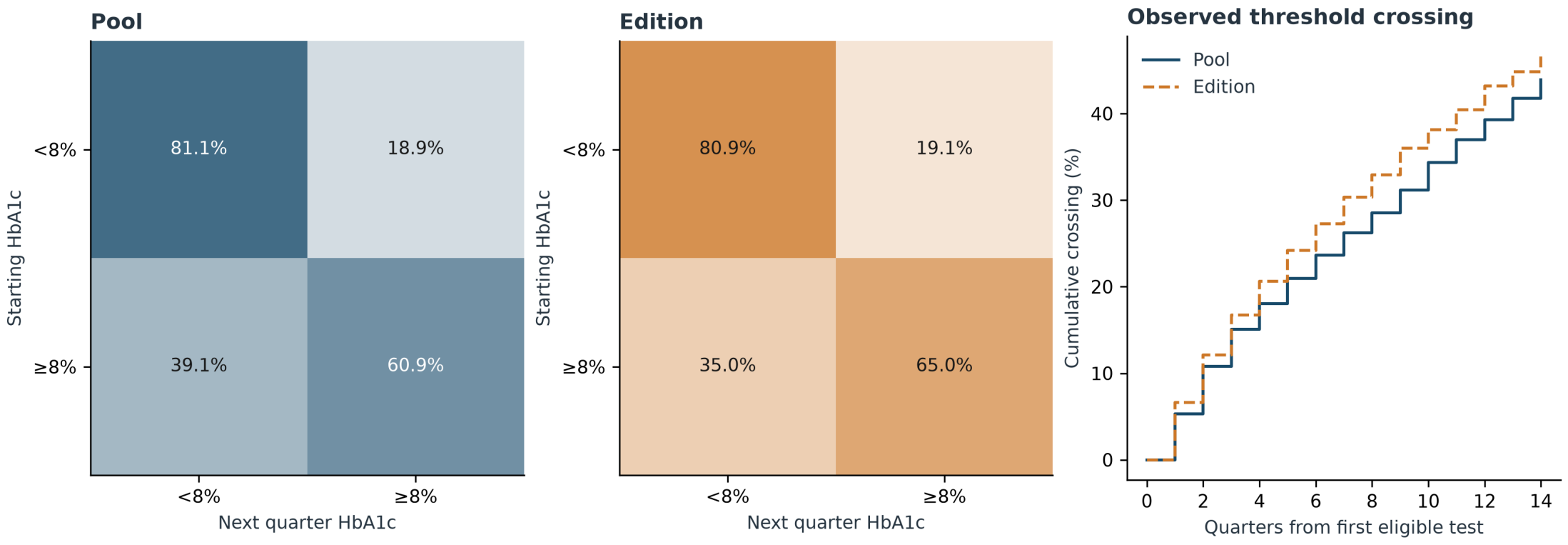

**Figure 5.** The laboratory layout includes 45,991 pool records and 98,250 edition histories. Left and centre show row percentages for consecutive measured quarters. Right shows the first observed crossing from below the HbA1c threshold, censoring at the last measurement. The curve ends before a sparse real event increment. Testing intensity affects when a crossing is observed.

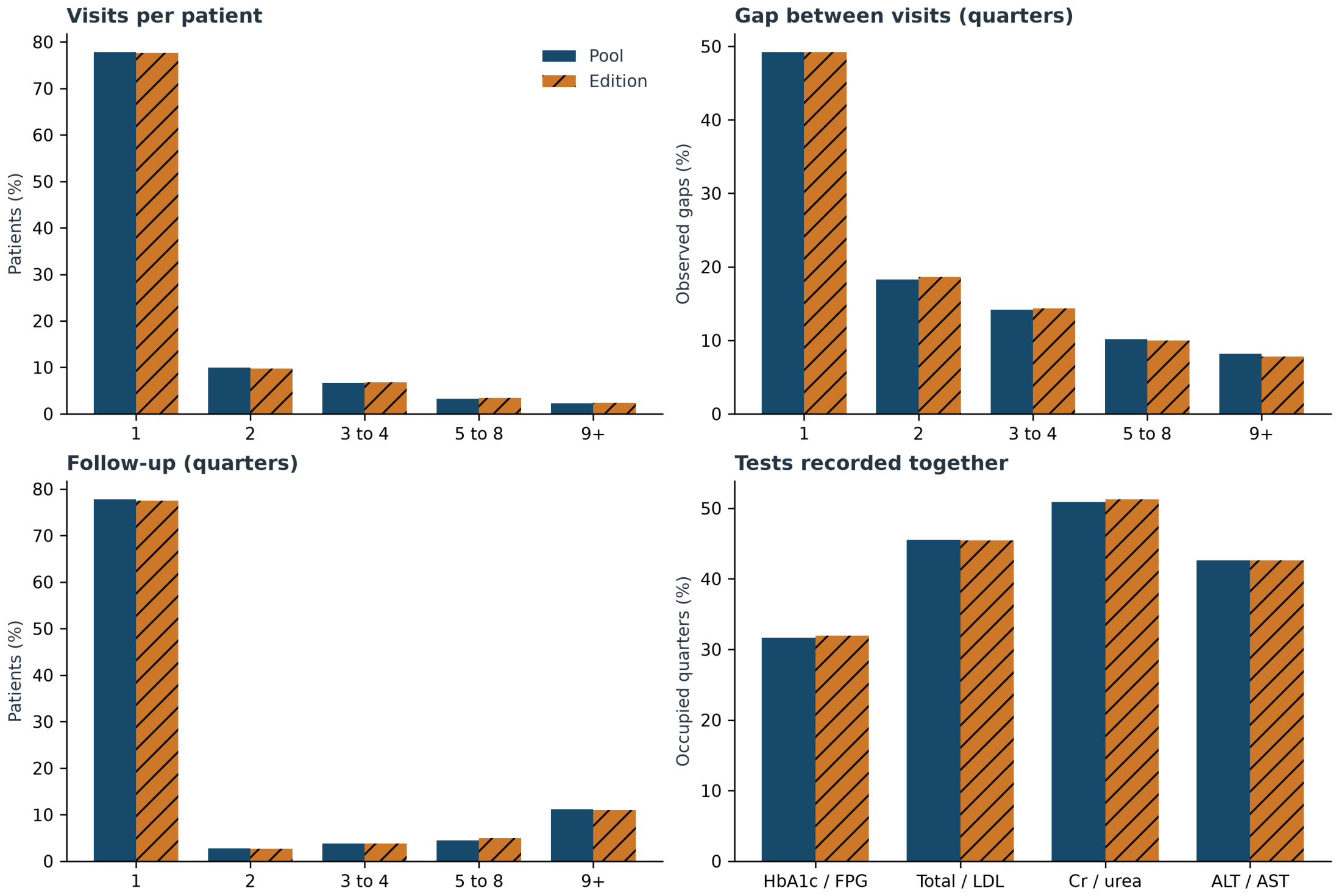

**Figure 6.** The laboratory layout includes 45,991 pool records and 98,250 edition histories. Visits are occupied quarters. Gaps use only returning patients. Follow-up includes empty

quarters. Co-ordering is the fraction of all occupied quarters with both tests. The predominance of single visits limits estimates of change over time.

On the frozen report card (Supplementary Table 5) the edition passed 6 of 6 laboratory and 3 of 6 clinic fidelity dimensions. The clinic’s individual-test and within-patient dimensions lost their passing verdicts when the edition was cut and coarsened, and its clinical-relation dimension had already failed on the unfiltered data. Classifiers told synthetic from real histories with AUROC 0.606 for the laboratory and 1.000 for the clinic, against a mark below 0.6.

In the clinic layer (Supplementary Table 3), weight was documented in 47.3% of pool quarters and 49.2% of edition quarters, but a BMI could be computed for 59.4% of pool patients and 48.4% of edition patients. Adding the visit answers gave no detectable improvement in predicting the next HbA1c.

## Usefulness

Figure 7 shows models trained on synthetic and on real data, scored on real patients. For validation patients with an eligible retest, the edition-trained AUROCs with 95% intervals were 0.729 (0.687 to 0.775) for glycated haemoglobin, 0.850 (0.791 to 0.895) for fasting glucose and 0.710 (0.634 to 0.779) for LDL. Matched models trained on real records scored 0.7436, 0.8813 and 0.7236. The unfiltered synthetic data had a separate independent test, with AUROCs of 0.7706, 0.8742 and 0.7528; the edition itself has none. For movement to a worse renal category, edition-trained and pool-trained models scored 0.788 and 0.801; for ASCVD risk progression, 0.734 and 0.803. The liver estimate is withheld for want of real events.

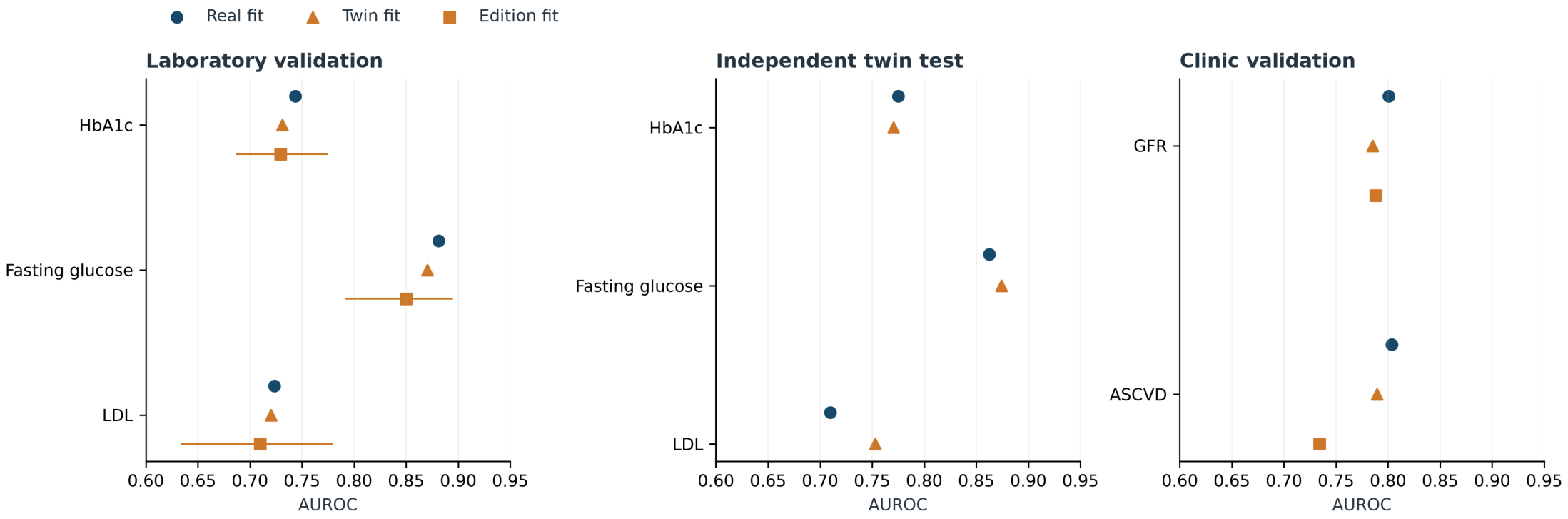

**Figure 7.** The laboratory validation and independent test projections contain 9,690 and 9,889 real records. The clinic validation cohort comprises 305 real records. Eligibility varies by endpoint. Laboratory validation uses 251, 763 and 291 real evaluation groups for HbA1c, fasting glucose and LDL. The twin points average five training draws. Edition bars are group-bootstrap intervals for one draw. On the independent test the corresponding group counts are 277, 763 and 324. Only the original twin recipes had this test. Clinic validation includes 198 GFR and 114 ASCVD groups. Triangles there denote the first clinic profile model. The sparse liver endpoint is withheld. Retesting and score availability

determine eligibility. The edition had lower ASCVD discrimination than its pool comparator.

## Empirical privacy

Figure 8 gives the results for the unfiltered data, the edition and the sample. A trained membership attack scored AUROC 0.509 on the edition’s laboratory layout and 0.501 on its clinic layout. All 13 sensitive-field comparisons stayed within the margin of 0.1 between pool and validation patients. For rare patterns, extreme values and repeated sequences, the highest upper 95% limit of the excess over unseen patients was +1.588 percentage points in the edition, and the highest point estimate in the sample was +0.725, against a margin of +2. The edition is judged on an upper limit and the sample on a point estimate, so equal pass labels carry different uncertainty.

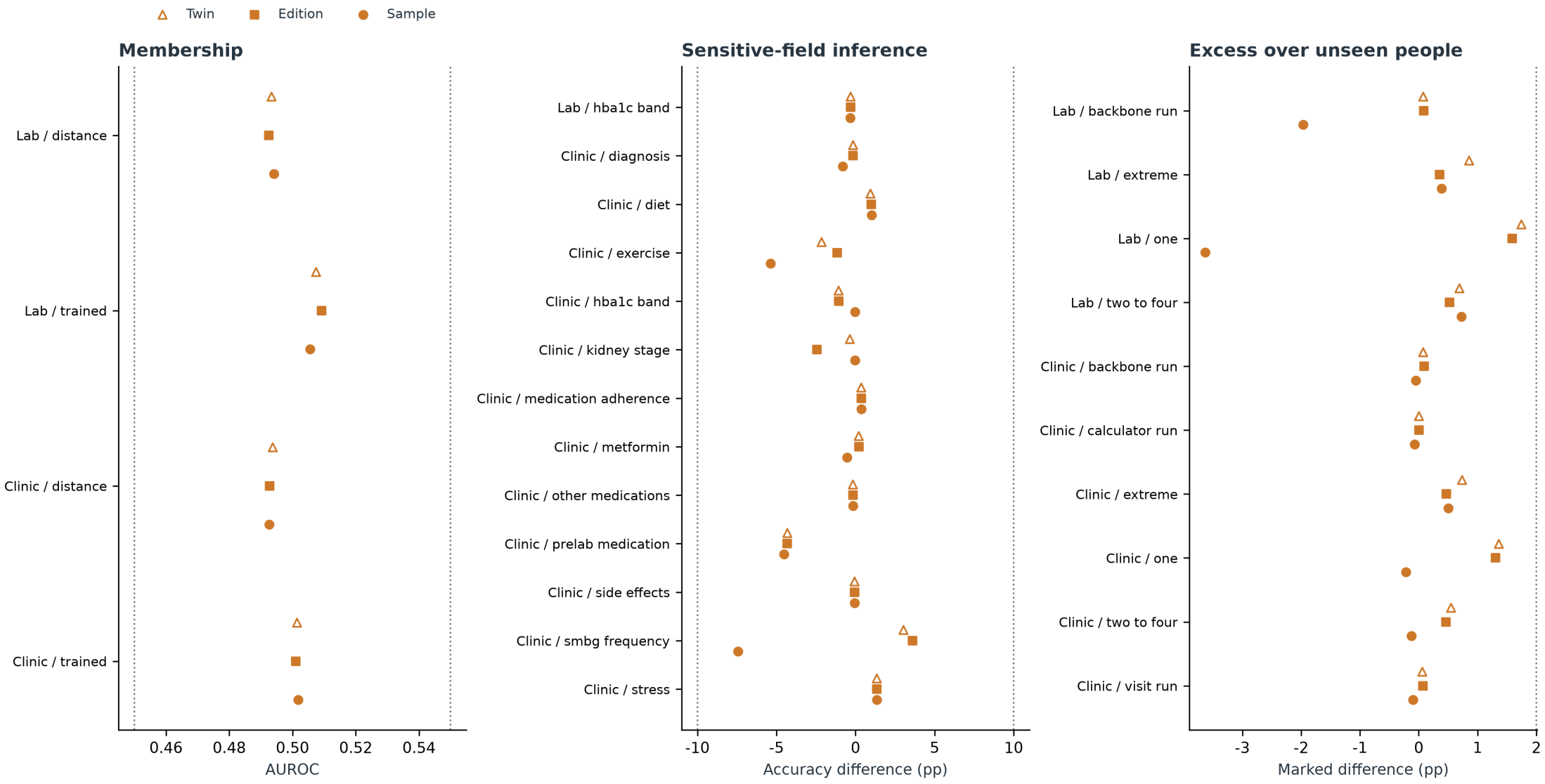

**Figure 8.** The original twin, edition and sample contain 200,000, 194,745 and 1,000 synthetic histories. The fitting-pool panels match validation layout sizes of 9,690 laboratory or 9,950 clinic records. Inference uses only people with the target recorded. Points compare pool with validation. Dotted lines mark the protocol limits. Excess uses the upper 95% limit for the twin and edition, and the point estimate for the enriched sample. The original twin failed separate near-copy and unique-profile checks. Passing these named attacks gives no formal privacy guarantee. Reusing the validation cohort limits independence.

# Usage notes

Choose the layout that holds the evidence the question needs. A medicine event documents a class mentioned in the record; neither it nor a reported answer establishes dispensing or consumption. Reported duration and a first observed crossing do not establish incident disease. The benchmark tasks are defined in the supplement; a benchmark run on the sample alone measures transfer between synthetic histories and cannot replace evaluation on real patients.

## Limitations

The data reflect a laboratory and a diabetes clinic, whose location is not disclosed here; entry depends on being tested or attending, and follow-up on returning. They cannot establish prevalence, treatment effects or individual prognosis. Estimated units and dates add uncertainty, and coarsening alters the tails.

Clinic histories remain distinguishable from real records, and the failed clinic verdicts matter for analyses of trajectories or repeated scores.

Held-back validation results had been viewed in aggregate by earlier steps, and the privacy assessment opened validation 3 times. The later rule sets were written after earlier results were known. The independent test of the unfiltered data does not validate the edition’s later changes. The privacy measures cover the specified attacks and comparisons; a different attacker or an external linkage source could give a different result. There is no formal privacy guarantee and no prospective or external clinical validation.

## Code availability

The code is not publicly available. The procedures are described in this paper and its supplement. Requests about the methods can be addressed to the author.

## Declarations

**Ethics statement.** This work is a retrospective secondary analysis of records that were collected in the course of routine care at one clinical laboratory and one diabetes clinic between 2012 and 2025. No patient was contacted, no intervention took place and no new data were collected for it. Since 2011 every patient of the laboratory and of the clinic has signed a written data consent form at registration. The form permits the use of the patient’s data for research and for commercial purposes, including disclosure to third parties and transfer abroad. The records are held by NexTechnologies OÜ (Tallinn, Estonia) under documented transfer from the laboratory and the clinic; the company is the controller of the data and carried out all processing. A data protection impact assessment was completed and the processing is entered in the controller’s record of processing activities. No research ethics committee reviewed this work: under the legal advice obtained by the data holder, the analysis of consented, routinely collected records by their controller and the licensing of a synthetic dataset derived from them did not require such review. All processing of patient records took place on the controller’s own equipment and no patient record was transferred to any other party. Only aggregate results are reported, and any cell resting on fewer than ten patients is suppressed.

**Competing interests.** NexTechnologies OÜ holds the source records and licenses the synthetic dataset described here for a fee. The author is the founder and chief executive of NexTechnologies OÜ and has a financial interest in that licensing.

**Funding.** This work received no external funding.

**Author contributions.** The author conceived the work, directed every step, decided the questions put to the data and approved the results.

**Use of AI tools.** The software for data repair, generation, evaluation and privacy assessment was written and reviewed with the help of AI coding assistants (OpenAI Codex and Anthropic Claude), working under written briefs from the author. Under the project’s handling rules these tools worked from counts and scores; patient records were processed only by programs running on the data holder’s equipment. AI tools also produced the first draft of this manuscript from the recorded results. The author reviewed the manuscript and takes responsibility for all content.

**Data availability.** An evaluation sample of 1,000 synthetic patients, with the data dictionary and a benchmark script, is openly available on Zenodo (https://doi.org/10.5281/zenodo.24722874) under non-commercial terms of use. The full edition is available to named recipients under a commercial or a research licence from the data holder (salamat@ayazdi.net). The source records are not available. The supplementary material is deposited with the evaluation sample on Zenodo (DOI 10.5281/zenodo.24722874).

**Acknowledgements.** The author thanks the clinic’s diabetologist for clinical review of the work.